\documentclass[%
 reprint,
superscriptaddress,
 amsmath,amssymb,
 prb,
 floatfix,
aps,twocolumn]{revtex4-2}

\usepackage{graphicx}
\usepackage{dcolumn}
\usepackage{bm}
\usepackage{hyperref}
\usepackage{physics}
\usepackage{xcolor}
\usepackage{braket}
\usepackage{float}

\begin{document}


\title{Optical control of surface Dirac states and bulk topology in \texorpdfstring{Bi$_2$Se$_3$}{Bi2Se3}}

\author{Victor Bernal}
 \affiliation{Departamento de Física,
Área de Física, Universidad de Panamá,
Ciudad Universitaria 3366 Octavio Mendez Pereira, Panama}

\author{Oliver Lira}
\affiliation{Departamento de Física,
Área de Física, Universidad de Panamá,
Ciudad Universitaria 3366 Octavio Mendez Pereira, Panama}

\author{Camilo Granados}
\affiliation{Eastern Institute of Technology, Ningbo, China.}

\author{Michael Chini}
\affiliation{The Ohio State University, Columbus, OH 43210, USA}

\author{Alexis Chacón}
\email{alexis.chacon-s@up.ac.pa}
\affiliation{Departamento de Física,
Área de Física, Universidad de Panamá,
Ciudad Universitaria 3366 Octavio Mendez Pereira, Panama}
\affiliation{Sistema Nacional de Investigación de Panamá, Building 205, Ciudad del Saber, Clayton Panamá}
\affiliation{Centro de Investigación con Técnicas Nucleares, Universidad de Panamá, Panamá}

\date{\today}

\begin{abstract}
Light-induced control of quantum materials provides a route to engineer
electronic topology on ultrafast timescales. Here we show that a two-color
field composed of counter-rotating circularly polarized components at
frequencies $\omega$ and $2\omega$ enables controlled manipulation of the
topology of the prototypical three-dimensional topological insulator
Bi$_2$Se$_3$, which the drive carries from its equilibrium $\mathbb{Z}_2$ phase
into a spin-Weyl topological insulator (SWTI) and finally into a trivial
insulator. Using a perturbative light--matter framework combined with
effective bulk and surface Hamiltonians, we derive the field-induced
renormalization of the electronic couplings and show that the driven surface
states acquire a tunable mass gap accompanied by a half-quantized surface Hall
conductivity, $\sigma_{xy}^{\mathrm{surf}}$. The magnitude and sign of this
response are controlled by the orientation of the bichromatic waveform, i.e.~the phase difference between the two colors, the
driving frequency, and the field strength. In the bulk, that transition is driven by the simultaneous breaking of inversion ($\mathcal{P}$) and time-reversal ($\mathcal{T}$) symmetries. Spin-Chern-number calculations characterize the
evolution of the insulating bulk topology, while band inversions signal the
emergence of the trivial phase. Our results establish two-color driving
as a route to control both surface Hall responses and bulk topological phase
transitions in three-dimensional (3D) quantum materials. The construction is perturbative in the drive, with both colors below the bulk gap: at $\hbar\omega=0.14$~eV ($\lambda_\omega\simeq8.86~\mu\mathrm{m}$) the surface gap reaches $28$~meV at $1.35$~MV\,cm$^{-1}$ and the bulk transition occurs at $1.45$~MV\,cm$^{-1}$.
\end{abstract}

\maketitle

\section{Introduction}

Topological materials have emerged as a major research frontier in condensed matter physics owing to their ability to host electronic phases characterized by robust topological invariants and protected by fundamental symmetries \cite{hasan2010,qi2011_tisc}. Among them, three-dimensional topological insulators (TIs) exhibit an insulating bulk coexisting with metallic surface states that possess a Dirac-like dispersion and are protected by time-reversal symmetry through a $\mathbb{Z}_2$ topological classification \cite{fu2007_3DTI,kane2005_z2}. Within this family, Bi$_2$Se$_3$ has become the prototypical material due to its relatively large bulk band gap ($\sim0.3$ eV), simple surface-state spectrum, and extensive experimental characterization through photoemission and transport measurements \cite{zhang2009,xia2009,Pan2011,liu2010}. These properties have also established Bi$_2$Se$_3$ as an ideal platform for exploring strong-field and ultrafast phenomena in topological matter \cite{wang2021_2DBi2Se3,Li2026,Ponzoni2023,Sobota2012,Giorgianni2016,Baykusheva2021}. The development of ultrafast laser technologies has enabled the manipulation of electronic band structures on femtosecond timescales, opening new opportunities for nonequilibrium control of quantum materials \cite{Oka2009,Kitagawa2010,Kitagawa2011,Lindner2011,Bukov2015,Oka2019}. 

\suppressfloats[t]
\begin{figure*}[!htbp]
\centering
\includegraphics[width=\textwidth]{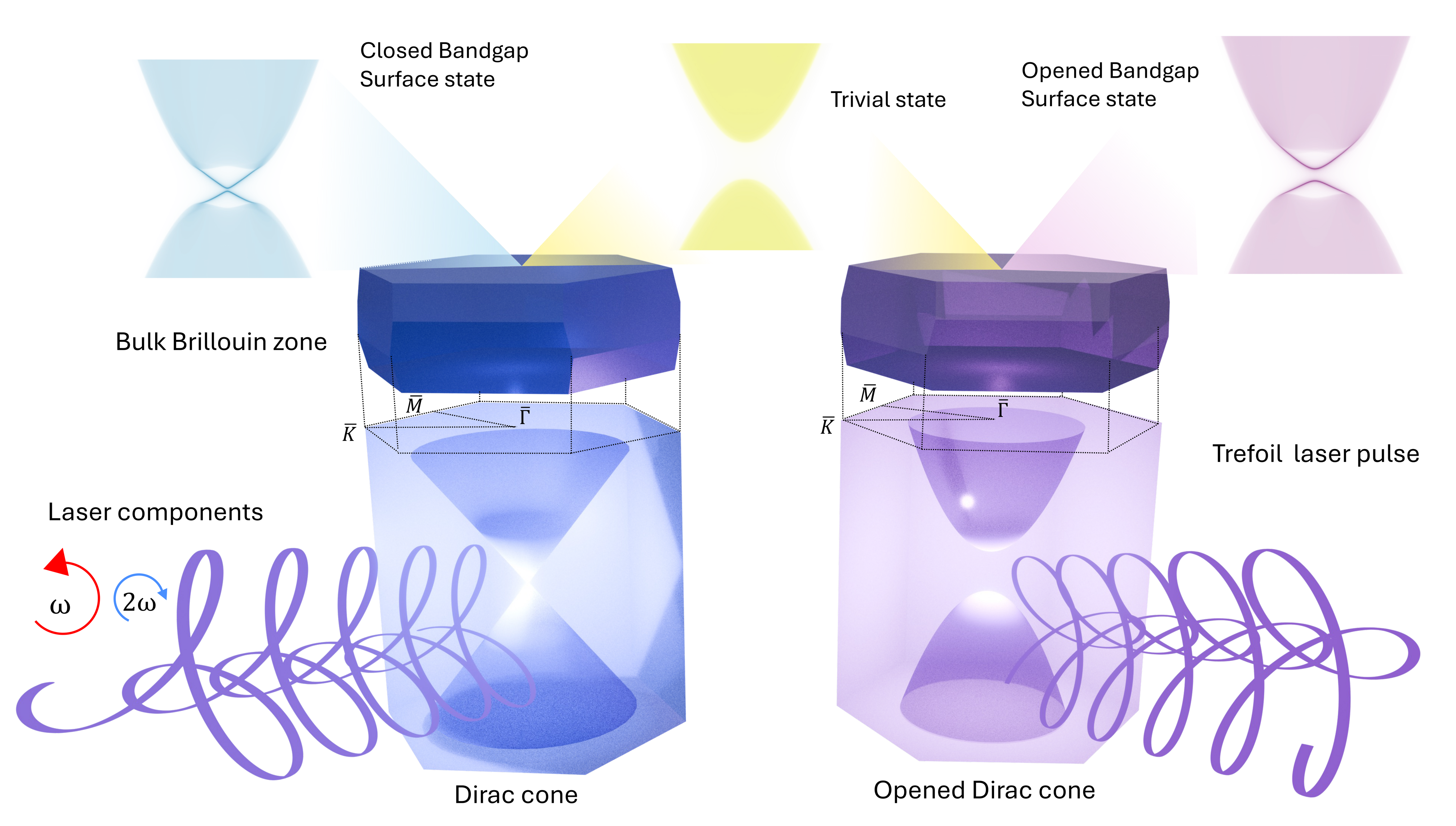}
\caption{Optical control of surface Dirac states and bulk topology in Bi$_2$Se$_3$. A bichromatic pump of two counter-rotating circular fields at $\omega$ and $2\omega$ drives the crystal along $\hat z$, and the two fields trace a $C_{3z}$-symmetric trefoil whose orientation
is set by the relative phase $\phi$. The relative phase $\phi$ is the azimuth of that trefoil in the $xy$ plane, so advancing it by $\pi$ rotates the three lobes by $60^\circ$ without changing either amplitude. The waveform breaks time-reversal and inversion symmetries and controls two responses. On the surface it opens a $\phi$-tunable signed Dirac mass,
$\Delta_{\mathrm{surf}}(\phi)=\Delta_{\max}|\sin\phi|$, turning the gapless
closed-bandgap cone (left) into the massive opened-bandgap cone (right) and
reversing the half-quantized surface Hall response
$\sigma^{\mathrm{surf}}_{xy}=\pm e^{2}/2h$ with the sign of the
mass~\cite{Chu2011SurfaceEdge,Xu2021LightQAHE}. In the bulk, the field amplitude
$E_0$ drives the spin-Chern topology~\cite{Prodan2009,Lin2024SpinResolved} from the
strong topological insulator through a spin-Weyl topological insulator ($C_s=1$) and
to a trivial insulator (middle), reached by a bulk band
inversion at $\Gamma$. The hexagonal prism marks the bulk Brillouin zone (BZ) and its
$(111)$ projection, with high-symmetry points $\overline{\mathrm{K}}$,
$\overline{\Gamma}$ and $\overline{\mathrm{M}}$.}
\label{fig:scheme}
\end{figure*}

Periodic driving can generate effective Floquet Hamiltonians with properties absent in equilibrium, providing a versatile route toward dynamical band engineering and light-induced topological phenomena \cite{Wang2013,Mahmood2016,McIver2020}. In particular, strong-field waveforms have been shown to control valley and topological degrees of freedom within a single optical cycle in two-dimensional  (2D) materials \cite{jimenezgalan2020_lightwavecontrol}. More recently, tailored laser fields have been demonstrated to emulate Haldane-like mass terms and induce ultrafast transitions between distinct topological regimes in laser-dressed crystals \cite{mitra2024_haldane_hBN}. These advances naturally motivate extending coherent lightwave control to 3D topological insulators, where the Dirac surface states offer a unique platform for Floquet-Bloch engineering and nonequilibrium topological phenomena \cite{Wang2013,Fregoso2013,Mahmood2016}. Previous studies have investigated phase transitions in Bi$_2$Se$_3$ through chemical substitution, strain engineering, and disorder \cite{Brahlek2012,Liu2011_strain,Brahlek2016}. In contrast, the possibility of inducing and controlling such transitions using tailored multicolor laser fields remains comparatively unexplored. At the theoretical level, high-frequency Floquet approaches have shown that periodic driving can generate effective Hamiltonians with emergent topological properties \cite{Kuwahara2016,Kim2024}. These demonstrations, however, share two defining features: (i) they operate on 2D lattices, and (ii) they proceed in a single direction, converting a topologically trivial equilibrium host into a driven topological phase. In such settings, perturbative treatments have shown that laser dressing induces effective next-nearest-neighbor couplings and symmetry-breaking mass terms that open light-induced gaps and generate anomalous photocurrents in otherwise trivial materials \cite{jimenezgalan2020_lightwavecontrol,mitra2024_haldane_hBN}. Optical manipulation of 3D topological materials has also been demonstrated, including the opening of gaps in Dirac surface states~\cite{Xu2021LightQAHE}. However, the coherent manipulation of surface Dirac physics and bulk topology within a single waveform-controlled electronic driving protocol has not been addressed.

Here, we show that tailored bichromatic fields provide  such control in Bi$_2$Se$_3$, allowing the surface Dirac mass, spin texture, and Hall response to be manipulated while simultaneously driving the 3D bulk across distinct topological regimes and ultimately into a trivial insulating phase. A schematic illustration of the proposed mechanism is presented in Fig.~\ref{fig:scheme}. We first focus on the surface response driven by bicircular pulses, where the relative phase $\phi$ sets the sign of the light-induced Dirac mass and thus reverses the spin texture and the (half-quantized) surface Hall conductivity and then we turn to the bulk, showing how the drive amplitude $E_0$ controls a light-induced topological phase transition between a spin-Weyl topological insulator and a trivial insulator.

Three results define the present work. (i) The relative phase of the two
colors, at fixed helicities, amplitudes and cycle-averaged intensity, sets the
sign of the surface Dirac mass, and therefore reverses the out-of-plane
spin polarization and the intrinsic Hall contribution of the cone while leaving
the gap magnitude untouched. (ii) The same waveform acts on the bulk: raising
the amplitude at fixed phase carries the crystal from the spin-Weyl topological
insulator into a trivial insulator, a transition we read at once in the
spin-Chern winding, in the annihilation of the spin-Weyl nodes, in the closure
of the bulk charge gap and in the reversal of the orbital polarization at
$\Gamma$. (iii) The two knobs act on different microscopic processes: the
relative phase controls the single-hop interference mass, while the amplitude
ratio suppresses the two-step contribution.

This is what separates the bichromatic protocol proposed here from the optical gapping of
topological-insulator surfaces reported before. A single circular drive also
opens a surface gap and produces a half-quantized Hall contribution whose sign
follows the handedness of the light~\cite{Xu2021LightQAHE}, but the sign is then
a binary property of the polarization, the control is exhausted once the
helicity is chosen, and the effect is confined to the outermost layers while
the interior is left unaffected. The calculation of
Ref.~\cite{Xu2021LightQAHE} is moreover carried out at $\hbar\Omega=5$~eV, far
above the gap, for the accuracy of the high-frequency expansion, and its authors
note there that a photon energy below the $0.3$~eV bulk gap would be more
favorable experimentally, since it reduces absorption and heating.  The present construction operates in precisely that regime, at
$\hbar\omega=0.14$~eV ($\lambda_\omega\simeq8.86~\mu\mathrm{m}$) with both colors below the gap, and adds
to it a control that a single color does not have. Here the control parameter is
continuous and is the orientation of the waveform rather than its handedness, it
passes through a gapless point twice per period, and it operates on the surface
and on the bulk within one driving protocol. These three signatures can be tested in a direct way, a surface gap following
$|\sin\phi|$, a spin polarization and a Hall contribution that reverse between
$\phi=\pi/2$ and $\phi=3\pi/2$ at a fixed gap.


\section{Theoretical methods}
\subsection{Undriven models}

We start from the four-band tight-binding model (TBM) of
Ref.~\cite{Mao2011} for the Bi\textsubscript{2}Se\textsubscript{3} family of
materials with rhombohedral crystal structure and space group
$D^5_{3d}(R\bar{3}m)$, illustrated in Fig.~\ref{fig:crystal-structure} of the Supplemental Material
(SM). The Hamiltonian reads
\begin{equation}
\hat{H}(\mathbf{k}) = \hat{\epsilon}(\mathbf{k}) + \sum_{i=1}^3 \bigl(\hat{t}_{\mathbf{a}_i} e^{i\mathbf{k}\cdot\mathbf{a}_i} + \hat{t}_{\mathbf{b}_i} e^{i\mathbf{k}\cdot\mathbf{b}_i} +\,\mathrm{h.c.} \bigr),
\end{equation}
where $\hat{\epsilon}(\mathbf{k})$ is the onsite term, while
$\hat{t}_{\mathbf{a}_i}$ and $\hat{t}_{\mathbf{b}_i}$ denote two
sets of elementary hopping matrices associated with the
lattice vectors $\mathbf{a}_i$ (interlayer) and $\mathbf{b}_i$ (intralayers). The Hamiltonian can be
written in the compact form
\begin{equation}\label{dirac_compact}
\hat{H}(\mathbf{k}) =\sum_{i=0}^5 \mathbf{h}_i(\mathbf{k}) \hat{\Gamma}_i,
\end{equation}
where $\hat{\Gamma}_i$ are Dirac matrices and $h_i(\mathbf{k})$ are
momentum-dependent coefficients. To describe the surface states, we use the model of
Ref.~\cite{Baykusheva2021}, derived from the bulk TBM of Ref.~\cite{Mao2011} in a slab
geometry with open boundary conditions along $\hat z$ and periodic boundary
conditions in the surface plane. The resulting Hamiltonian can be written as
\begin{equation}
\hat{H}^s (\mathbf{k}) =\sum_{i=0}^3 \mathbf{h}_i^s(\mathbf{k}) \hat{\sigma}_i,
\end{equation}
where $\hat{\sigma}_i$ are Pauli matrices and
$\mathbf{h}_i^s(\mathbf{k})$ depend on the surface momentum
$\mathbf{k}=(k_x,k_y)$. The explicit forms of
$\mathbf{h}_i^s(\mathbf{k})$ are also summarized in
the SM (\ref{apx_a}).

\subsection{Dressed system models}
Under the periodic drive, the hoppings are renormalized by Peierls phases. We construct the dressed bulk model using time-dependent perturbation theory, in the spirit of Ref.~\cite{jimenezgalan2020_lightwavecontrol}. The resulting
effective Hamiltonian is
\begin{align}\label{eq:dressed-bulk}
\hat{H}(\mathbf{k}) &= \hat{\epsilon}(\mathbf{k}) + \sum_{i=1}^3 \bigl(\hat{t}_{\mathbf{a}_i}^{\phi} e^{i\mathbf{k}\cdot\mathbf{a}_i} + \hat{t}_{\mathbf{b}_i}^{\phi} e^{i\mathbf{k}\cdot\mathbf{b}_i} \\
&\quad + \hat{t}_{\bm{\lambda}_i}^{\phi} e^{i\mathbf{k}\cdot\bm{\lambda}_i} +\,\mathrm{H.c.} \bigr), \notag
\end{align}
where the superscript $\phi$ denotes a laser-dependent effective hopping. The
elementary hoppings $\hat t_{\mathbf a_i}^{\phi}$ and
$\hat t_{\mathbf b_i}^{\phi}$ are obtained from the zero-harmonic Peierls average, and the $\{\bm{\lambda}_i\}$ terms are light-induced hoppings generated by virtual two-step processes,

\begin{equation}
\hat t_{\boldsymbol{\lambda}_{\ell}}^{\phi}
=
\sum_{(i,j)\in\mathcal S_{\boldsymbol{\lambda}_{\ell}}}
\hat t_{\boldsymbol{\eta}_i}
\hat{\mathcal O}_{\boldsymbol{\eta}_i,\boldsymbol{\eta}_j}
\hat t_{\boldsymbol{\eta}_j}.
\end{equation}
Here the set $\mathcal S_{\boldsymbol{\lambda}_{\ell}}$ is defined as

\begin{equation}
\mathcal S_{\boldsymbol{\lambda}_{\ell}}=
\left\{
(i,j)\,\middle|\,
\boldsymbol{\eta}_i+\boldsymbol{\eta}_j=\boldsymbol{\lambda}_{\ell}
\right\},
\end{equation}
namely, the set of all ordered pairs of elementary hopping vectors whose sum
produces the second order displacement $\boldsymbol{\lambda}_{\ell}$. The SM (\ref{apx_b}) summarizes the low-frequency derivation and the practical
procedure used to construct the dressed bulk hoppings.

For the surface, the bicircular waveform renormalizes its hoppings through the same virtual two-step processes introduced for the bulk in Eq.~\eqref{eq:dressed-bulk}. The resulting light-dressed surface Hamiltonian retains the compact Dirac form
\begin{equation}\label{eq:surface-dressed}
    \hat{H}^{s}(\mathbf{k};\phi)
    =\sum_{i=0}^{3}\tilde{h}^{s}_{i}(\mathbf{k};\phi)\,\hat{\sigma}_i,
\end{equation}
where $\hat{\sigma}_0$ is the identity, $\hat{\sigma}_{1,2,3}$ are the Pauli
matrices, and the light-dressed coefficients
$\tilde{h}^{s}_{i}(\mathbf{k};\phi)$ are obtained from the driven surface
hoppings.


\section{Results}
\subsection{Surface-state gap control}

We first ask what the bichromatic drive does to the single Dirac cone of the
$(111)$ surface, and in particular whether the waveform can gap it and set the
sign of that gap. We therefore evaluate the dressed surface Hamiltonian of
Eq.~\eqref{eq:surface-dressed} at the Dirac point and expand around it.

The essential effect of the drive is to
generate a nonzero $\hat{\sigma}_3$ component at the Dirac point,
$m(\phi)\equiv\tilde{h}^{s}_{3}(\mathbf{0};\phi)$. Since $\hat{\sigma}_3$ is odd
under time reversal while the two linear terms are even, this component acts as
a time-reversal-breaking Dirac mass, and the SM (\ref{apx_c}) derives it
explicitly from the driven surface hoppings. Linearized about
$\overline{\Gamma}$, the averaged Hamiltonian takes the massive Dirac form
\begin{equation}\label{eq:surface-dirac}
\hat{H}^{s}(\mathbf{k};\phi)\simeq
\hbar v_{\mathrm{eff}}\left(k_y\hat{\sigma}_1-k_x\hat{\sigma}_2\right)
+ m(\phi)\,\hat{\sigma}_3,
\end{equation}
where $v_{\mathrm{eff}}$ is the surface Dirac velocity reduced by the real part of the zero-photon Peierls factor, and corrections of second order in the surface momentum are omitted. The dispersion changes from the massless
$\mathcal{E}_{\pm}=\pm\hbar v_{\mathrm{eff}}|\mathbf{k}|$ to
$\mathcal{E}_{\pm}=\pm\sqrt{\hbar^{2}v_{\mathrm{eff}}^{2}|\mathbf{k}|^{2}+m(\phi)^{2}}$, opening a direct
surface gap $\Delta_{\mathrm{surf}}(\phi)=2|m(\phi)|$. This is the same massive-Dirac
mechanism by which a time-reversal-breaking Zeeman term gaps a
topological-insulator surface~\cite{Chu2011SurfaceEdge}, except that here the
mass is set optically by the relative phase of the two colors rather than by a
static magnetic field. 

Both terms of the effective surface Hamiltonian contribute to the Dirac mass,
the cycle average giving an interference mass and the two-step correction
adding the contribution of the virtual processes,
\begin{equation}\label{eq:mass-split}
m(\phi)=m_{\mathrm{int}}(\phi)+m_{\mathrm{virt}}(\phi).
\end{equation}
The same split is used in the SM, Eq.~\eqref{eq:mass_total_decomposition}.

The interference mass follows exactly from the zero-photon Peierls
factor and involves only the
hopping amplitude $\lambda_z$ of the surface model. Its exact $\phi$-dependence is 
\begin{equation}\label{eq:mint-series}
\begin{gathered}
m_{\mathrm{int}}(\phi)=12\lambda_z\sum_{\substack{n>0\\ n\ \mathrm{odd}}}J_{2n}(x_1)\,J_n(x_2)\,\sin(n\phi),\\[4pt]
x_1=\frac{e\,a_0\,E_{\omega}}{\hbar\,\omega},\qquad
x_2=\frac{e\,a_0\,E_{2\omega}}{2\hbar\,\omega}
\end{gathered}
\end{equation}
where $J_n$ are Bessel functions of the first kind, whose index counts the number of photons exchanged with each color, and $x_1$ and $x_2$ are the amplitudes of the projection of each color's rotating vector potential onto an in-plane nearest-neighbor bond.

The two-step correction instead renormalizes pairs of successive hops, and here each drive acts separately. A photon of one color is absorbed in one hop and re-emitted in the second, through a virtual state detuned by the photon energy. Because both drives counter-rotate, they generate masses of opposite sign, whose first
nonzero amplitude contribution is
\begin{equation}\label{eq:mvirt}
m_{\mathrm{virt}}\simeq
\frac{3\lambda_a^{2}x_1^{2}}{\hbar\omega}\left(1-\frac{r^{2}}{8}\right),
\qquad r\equiv\frac{E_{2\omega}}{E_{\omega}}.
\end{equation}

Since there is no interference between the colors, this contribution is independent of the relative phase. It vanishes for
\begin{equation}\label{eq:ratio}
r\sim2\sqrt{2},
\end{equation}
at which the gap is completely fixed by the interference mass. At finite field, this value is shifted by higher-order corrections, which sets the working ratio $r\simeq2.8$ obtained numerically, used throughout. The two control parameters thus act on distinct processes: the relative phase and the amplitude ratio can set or suppress the contributions of single-hop and two-hop processes.

\begin{figure*}[!htbp]
    \centering
    \includegraphics[width=1.0\linewidth]{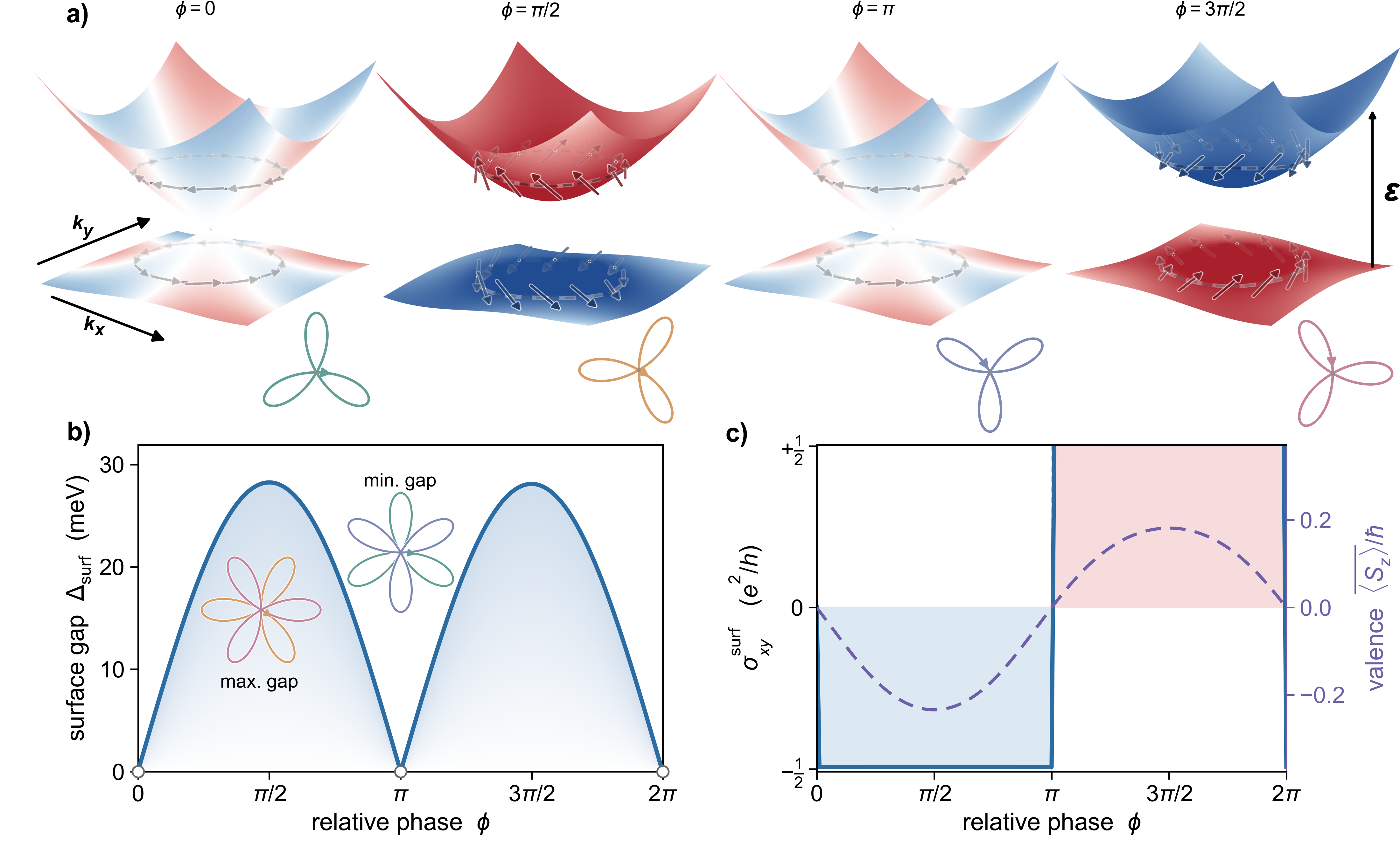}
    \caption{{\bf Waveform control of the surface Dirac mass, spin texture, and half-quantized Hall conductivity in light-driven Bi$_2$Se$_3$.} (a) Three-dimensional representation of the spin texture of the valence ($\mathcal{E}_{-}$) and conduction ($\mathcal{E}_{+}$) surface bands, evaluated along a ring of radius $k_r=0.043$~a.u. around the Dirac point for relative phases $\phi=0,\pi/2,\pi,3\pi/2$. Arrows represent the spin expectation value $\langle\mathbf{S}\rangle/\hbar$, while the color scale encodes its out-of-plane component, $\langle S_z\rangle/\hbar$. Red and blue regions indicate positive ($\langle S_z\rangle>0$) and negative ($\langle S_z\rangle<0$) out-of-plane spin polarization, respectively. The results are obtained from a low-frequency effective surface model driven by a counter-rotating $\omega$--$2\omega$ bicircular field with fundamental photon energy $\hbar\omega=0.14$~eV, field-amplitude ratio $E_{2\omega}/E_{\omega}=2.8$, and fundamental-field amplitude $E_{\omega}=1.35$~MV\,cm$^{-1}$, inside the SWTI phase. (b)~Direct surface energy gap at the $\overline{\Gamma}$ point as a function of the relative phase $\phi$ between the two driving fields. The gap follows $\Delta_{\mathrm{surf}}(\phi)=\Delta_{\max}|\sin\phi|$, with $\Delta_{\max}=28.2$~meV. The plotted quantity is the modulus of a signed mass: at this working point $m(\phi)=(14.09~\mathrm{meV})\sin\phi$, positive for $0<\phi<\pi$ and negative for $\pi<\phi<2\pi$, so the cusps at $\phi=0,\pi$ are sign changes of $m$ and not non-analyticities of the model. (c)~Intrinsic surface Hall conductivity $\sigma_{xy}^{\mathrm{surf}}$ of a single cone, regularized as the Berry flux through a disk of radius $k_c=0.32\,a_0^{-1}$ about $\overline{\Gamma}$ at zero temperature and with the lower branch fully occupied [Eq.~\eqref{eq:sigma_xy_loop}] (left axis) and angularly averaged out-of-plane valence-band spin polarization $\overline{\langle S_z\rangle}_{-}/\hbar$ (right axis) as functions of $\phi$. Both quantities reverse sign as $\phi$ changes from $\pi/2$ to $3\pi/2$, consistent with a reversal of the light-induced Dirac mass.}
    \label{fig:gap-control}
\end{figure*}

Figure~\ref{fig:gap-control} makes this control mechanism explicit. Panel~(b) shows that
the surface gap follows $\Delta_{\mathrm{surf}}(\phi) \propto |\sin\phi|$
with $\Delta_{\max}=28.2$~meV for this set of parameters, $E_{\omega}=1.35$~MV\,cm$^{-1}$, which lies inside the SWTI phase of Fig.~\ref{fig:phase-transition}, below the bulk transition at $1.45$~MV\,cm$^{-1}$, so that the cone is the surface state of the driven topological phase and the bulk gap stays open at every $\phi$, at least $45$~meV. The gap closes at $\phi=n\pi$, where the two colors
interfere so that $m(\phi)$ vanishes and the massless Dirac cone is restored, and
it is maximal at $\phi=\pi/2$ and $3\pi/2$. The
two-step term $m_{\mathrm{virt}}$ is suppressed at the working ratio
$E_{2\omega}/E_{\omega}\simeq2.8$, so the whole phase dependence is carried by
the single-hop interference mass $m_{\mathrm{int}}(\phi)\propto\sin\phi$ of
Eq.~\eqref{eq:mint-series}. The full semi-infinite calculation of the dressed bulk, which involves no projection onto a surface subspace, reproduces this gap at the same parameters [SM (\ref{apx_spin_ldos})]. Experimentally, the surface gap could be resolved using time- and angle-resolved photoemission spectroscopy (tr-ARPES), which directly probes the transient electronic dispersion under optical driving. The sign is made visible in panel~(a) by the out-of-plane spin texture, the spin lies essentially in plane at the gapless phases $\phi=0,\pi$, and tilts to $+\hat{z}$ or $-\hat{z}$ at the two massive phases. Panel~(c) confirms this through the cone-resolved intrinsic Hall response $\sigma^{\mathrm{surf}}_{xy}$ and the angularly averaged valence-band polarization $\overline{\langle S_z\rangle}_{-}$, the subscript denoting the band, both of which reverse sign as $\phi$ advances from $\pi/2$ to $3\pi/2$. At $\phi=0$ and $\pi$ the cone is gapless and the Berry flux of the occupied branch is not defined, so the step in panel~(c) is the limit of the two massive branches on either side and not a value the system takes at the gapless point. The relative phase hence acts as an all-optical switch for the sign of a massive surface Dirac fermion at fixed drive amplitude, while the amplitude sets the gap magnitude.

\subsection{Light-induced topological phase transition}

\begin{figure}[!htbp]
\centering
\includegraphics[width=1.0\columnwidth]{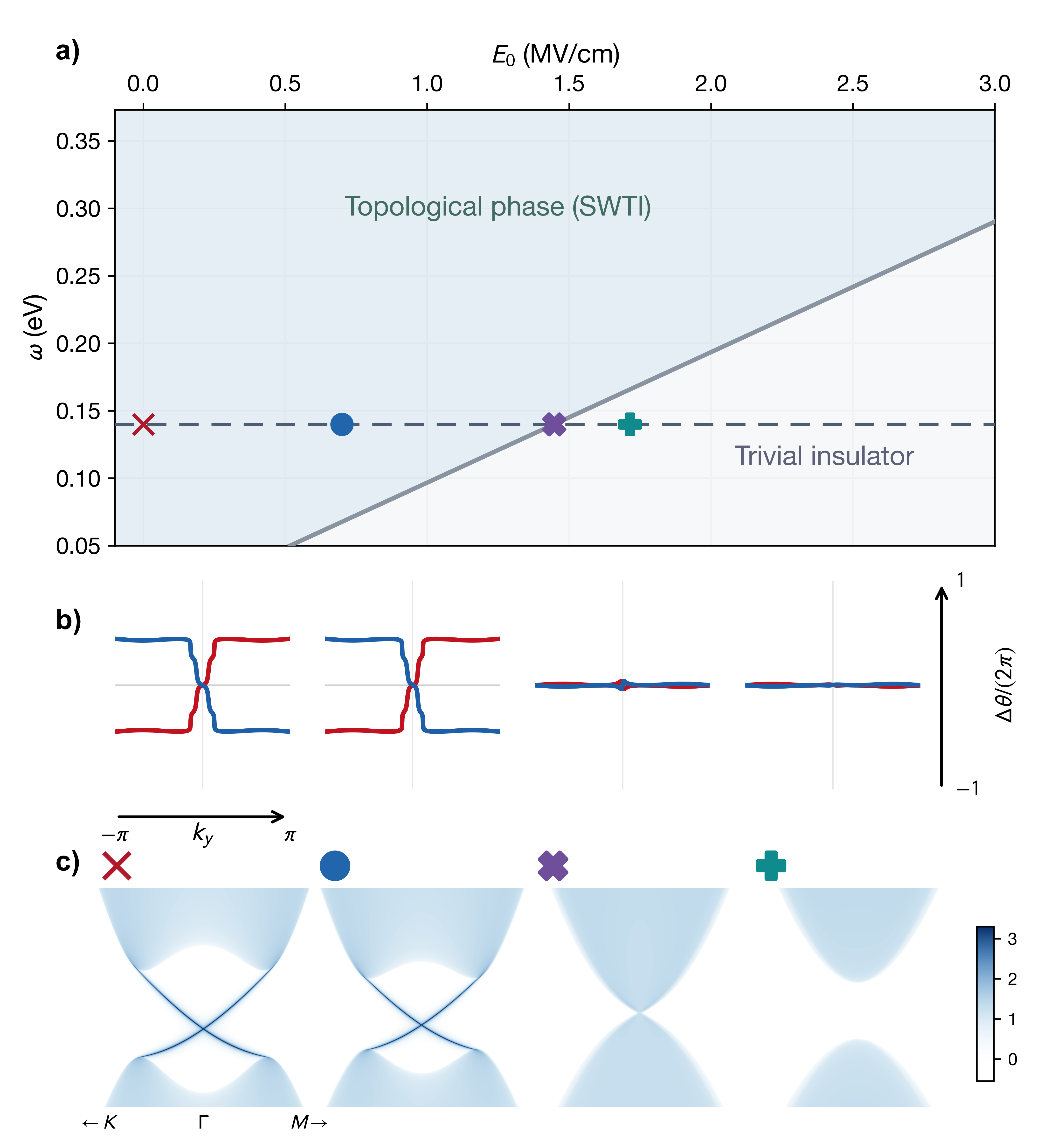}\caption{{\bf Light-induced topological phase transitions and surface-state evolution in Bi$_2$Se$_3$.} (a) Topological phase diagram in the plane of fundamental-field amplitude $E_{\omega}$ and photon energy $\hbar\omega$, obtained for a counter-rotating $\omega$--$2\omega$ bicircular driving field with fixed relative phase $\phi=\pi$ and amplitude ratio $E_{2\omega}/E_{\omega}=2.8$. The diagram identifies two regimes:~the spin-Weyl topological insulator (SWTI) and the trivial insulator. The horizontal dashed line at $\hbar\omega=0.14$~eV indicates the photon energy selected for the representative calculations. Four points are highlighted: the undriven strong topological insulator (red cross, $E_{\omega}=0$), the SWTI phase (blue circle, $E_{\omega}=0.70$~MV\,cm$^{-1}$), the SWTI--trivial transition, at which the bulk charge gap closes (purple cross, $E_{\omega}=1.45$~MV\,cm$^{-1}$), and the trivial phase (green plus, $E_{\omega}=1.71$~MV\,cm$^{-1}$). (b) Spin-resolved Wilson-loop spectra, expressed through the accumulated Wannier-center phases $\Delta\theta/(2\pi)$ of the two projected-spin sectors (red, spin up; blue, spin down), as functions of the normalized momentum $k_y\in[-\pi,\pi]$. In the undriven insulator and throughout the SWTI regime, the two spin sectors exhibit opposite winding, characteristic of a nontrivial spin topology. Across the transition, the winding structure evolves and eventually disappears in the trivial insulating regime, where the Wilson-loop phases become nearly flat. (c) Surface local density of states for a semi-infinite geometry along the high-symmetry path $K\leftarrow\Gamma\rightarrow M$, evaluated at the four representative points indicated in panel (a). The spectra illustrate the evolution of the surface Dirac states, their reconstruction near the topological phase boundaries, and their disappearance in the trivial insulating regime.}
\label{fig:phase-transition}
\end{figure}

Having established that the relative phase controls the surface Dirac mass, we
now fix $\phi=\pi$ and $E_{2\omega}/E_{\omega}=2.8$ and follow the bulk topology as~the fundamental amplitude $E_0$ is increased. Figure~\ref{fig:phase-transition} summarizes the result as a nonequilibrium phase diagram in the $(E_0,\hbar\omega)$ plane. Starting from the equilibrium strong topological insulator (STI), the drive
first stabilizes a spin-Weyl topological insulator (SWTI) and then, at a second amplitude, a trivial insulator.

Because the bicircular waveform carries a fixed handedness, it breaks both
time-reversal $\mathcal{T}$ and inversion $\mathcal{P}$, so the equilibrium
$\mathbb{Z}_2$ index is no longer defined, so the material
leaves the STI phase, and the relevant integer invariant is
the spin-Chern number built from the projected-spin operator $P\hat{S}_z P$,
where $P$ projects onto the occupied bands \cite{Prodan2009}. The spin-resolved (unfolded)
Wilson loops in the middle row of Fig.~\ref{fig:phase-transition} evaluate this invariant on the $k_z=0$ plane: the two projected-spin sectors wind in opposite directions (partner switching) in the undriven crystal and in the SWTI, giving a nontrivial spin-Chern number $C_s=1$, and become flat ($C_s=0$) at the transition and in the trivial regime. The semi-infinite surface local density of states (bottom row) provides the physical counterpart of this change, a sharp Dirac surface state bridges the gap in the topological regime and
disappears in the trivial regime.

The spin-Chern number of one plane is a diagnostic of the phase rather than its label. In a spin-Weyl topological insulator the spin-valence gap closes at isolated nodes, and $C_s$ of a constant-$k_z$ plane changes each time the plane crosses a node, so the invariant that labels the phase is the number of spin-Weyl node pairs, the spin-Weyl index $\mathrm{SWI}$~\cite{Lin2024SpinResolved,GonzalezUribe2023SWTI}, which is $3$ throughout the SWTI and drops to $0$ at the transition, where the nodes annihilate at $\Gamma$. The six nodes lie at an in-plane radius of about $0.09\,a_0^{-1}$ in the undriven crystal, shrinking to zero at the transition, and within $10^{-3}\,\pi/c$ of the basal plane, in two $C_3$ orbits displaced to opposite sides of it. At $\hbar\omega=0.14$~eV one orbit crosses $k_z=0$ at $E_\omega\simeq1.07$~MV\,cm$^{-1}$, so $C_s(k_z=0)$ is $1$ below that field and $0$ above it while the phase is unchanged. This is why Fig.~\ref{fig:phase-transition}(b) reads $C_s=1$ at $0.70$~MV\,cm$^{-1}$, and why the surface working point of Fig.~\ref{fig:gap-control}, $1.35$~MV\,cm$^{-1}$, lies in the same SWTI phase although $C_s(k_z=0)$ has already dropped there.

\begin{figure}[!htbp]
    \centering
    \includegraphics[width=1.0\linewidth]{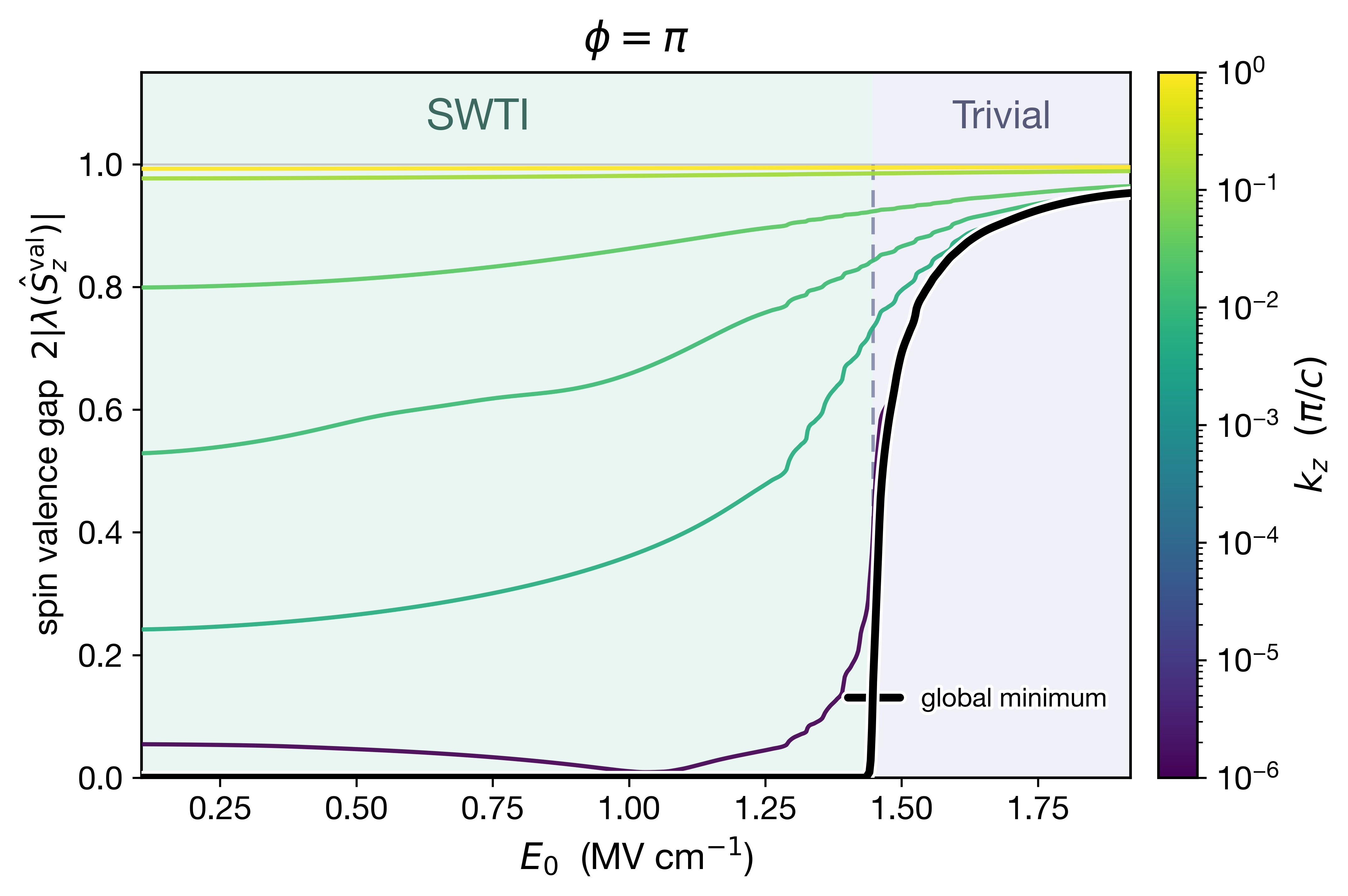}
    \caption{{\bf Spin-valence gap of driven Bi$_2$Se$_3$ at $\phi=\pi$ and
    $E_{2\omega}/E_{\omega}=2.8$.}
    Minimum over the in-plane momenta of each constant-$k_z$ plane of the projected-spin
    (spin-valence) gap $2\min|\lambda(P\hat{S}_z P)|$, where $P$ projects onto the two
    occupied bands, as a function of the fundamental field amplitude $E_0$. Colored
    curves correspond to constant-$k_z$ planes spanning $k_z\in[0,1.0]\,\pi/c$, and the
    black curve is their global minimum. Throughout the spin-Weyl topological insulator
    (SWTI) the spin-valence gap closes on isolated $k_z$ planes -- these zeros are the
    spin-Weyl points -- while the bulk charge gap stays open. The dashed line marks the
    SWTI--trivial transition at $E_0=1.45$~MV\,cm$^{-1}$, where the spin-Weyl points
    annihilate at $\Gamma$. Beyond it the spin-valence gap stays open everywhere and the
    system is a trivial insulator.}
    \label{fig:spin-gap}
\end{figure}

The nature of the driven topological phase is revealed by the spin-valence spectrum. Figure~\ref{fig:spin-gap} shows the minimum of the projected-spin gap $2\min|\lambda(P\hat{S}_z P)|$ over the in-plane momenta of each constant-$k_z$ plane as a function of $E_0$. Throughout the SWTI window the spin-valence gap closes on isolated $k_z$ planes while the electronic gap stays open, and these zeros are the spin-Weyl nodes.

\begin{figure}[!htbp]
\centering
\includegraphics[width=1.0\columnwidth]{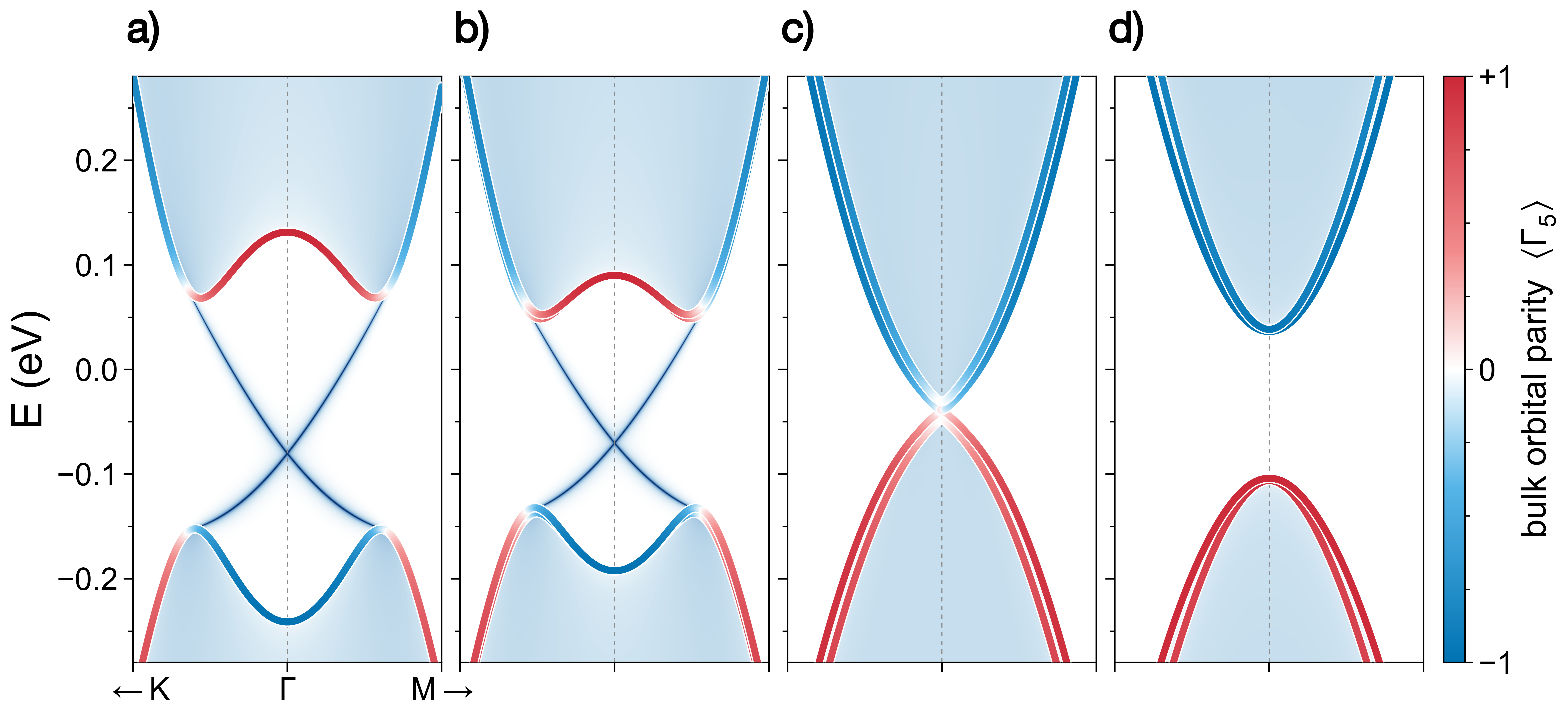}
\caption{{\bf Band inversion at $\Gamma$ and the loss of the surface Dirac cone.} Driven Bi$_2$Se$_3$ at fixed relative phase $\phi=\pi$ and driving frequency $\hbar\omega=0.14$~eV. In each panel, the blue color scale is the momentum-resolved surface density of states along the $\mathrm{K}\leftarrow\Gamma\rightarrow\mathrm{M}$ path, which resolves the topological surface (Dirac-cone) states inside the bulk gap, and superimposed solid lines encode the orbital polarization $\langle\Gamma_5\rangle$ of the bulk bands at $k_z=0$ (purple, $-1$; red, $+1$). The four panels correspond to drive amplitudes $E_\omega=0$, $0.70$, $1.45$, and $1.71$~MV\,cm$^{-1}$: (a) the undriven strong topological insulator, (b) the spin-Weyl topological insulator hosting a surface Dirac cone, (c) the SWTI--trivial transition, where the bulk charge gap closes and the orbital polarization at $\Gamma$ reverses so that the bulk bands invert, and (d) the trivial insulating regime in which the surface states are absent. The sequence illustrates the band inversion at $\Gamma$ and the loss of the topological surface state.}
\label{fig:band_inversion}
\end{figure}

Finally, the trivial endpoint can be traced to a bulk band inversion.
Figure~\ref{fig:band_inversion} follows the momentum-resolved surface density of
states together with the orbital polarization $\langle\Gamma_5\rangle$ of the bulk
bands at $k_z=0$ as the field is increased. The surface Dirac cone that bridges the bulk gap in the topological phase (a, b) survives until the orbital polarization at~$\Gamma$ reverses (c), i.e.\ until the bulk bands invert, beyond the inversion the surface states vanish and the system becomes a trivial insulator (d). The band inversion and the loss of the spin-Chern winding thus describe the same~transition from the orbital and the spin-resolved points of view.

\subsection{Computed observables}

Throughout, in surface quantities $\mathbf{k}=(k_x,k_y)$ is the two-dimensional
momentum of the $(111)$ surface Brillouin zone, whose high-symmetry points
$\overline{\Gamma}$, $\overline{\mathrm{K}}$, $\overline{\mathrm{M}}$ carry an overbar,
as distinct from the three-dimensional bulk $\mathbf k$.
We evaluate all observables on the static laser-dressed Hamiltonians constructed
above, the bulk model of Eq.~\eqref{eq:dressed-bulk} and the surface model of
Eq.~\eqref{eq:surface-dressed}, whose light-induced hoppings follow to second order
in the drive from time-dependent perturbation theory (\ref{apx_b}, \ref{apx_c}). The
surface Dirac mass is the $\hat{\sigma}_3$ component of the dressed surface
Hamiltonian at $\overline{\Gamma}$,
\begin{equation}
m(\phi)=\tfrac{1}{2}\operatorname{Tr}\!\left[\hat{\sigma}_3\,
\hat H^{s}(\mathbf{0};\phi)\right].
\end{equation}
Writing $|u_{\pm}(\mathbf{k})\rangle$ for the conduction and valence
eigenstates of $\hat H^{s}(\mathbf{k};\phi)$, the spin texture of Fig.~\ref{fig:gap-control}(a) is the expectation value of the physical spin operators $\hat{\mathbf S}=(\hbar/2)\bm{\sigma}$ of the surface basis (\ref{apx_a}) on a ring of radius $k_r$ about $\overline{\Gamma}$,
\begin{equation}
\langle S_a\rangle_{\pm}(\mathbf{k})
=\langle u_{\pm}(\mathbf{k})|\,\hat S_a\,|u_{\pm}(\mathbf{k})\rangle,
\qquad a=x,y,z,
\end{equation}
and panel~(c) shows the angular mean of $\langle S_z\rangle_{-}$ over that
ring, since the in-plane components wind once around it and average to zero, so the
out-of-plane part is the only one that survives.  The surface Hall conductivity is the intrinsic (Kubo--Berry) Berry flux of the
occupied surface band,
\begin{equation}
\begin{aligned}
\sigma^{\mathrm{surf}}_{xy}
&=\frac{e^{2}}{\hbar}\int\!\frac{d^{2}k}{(2\pi)^{2}}\,
\Omega_{-}(\mathbf{k}),\\[3pt]
\Omega_{-}(\mathbf{k})&=-2\,\mathrm{Im}\,
\langle\partial_{k_x}u_{-}|\partial_{k_y}u_{-}\rangle .
\end{aligned}
\label{eq:sigma_xy}
\end{equation}
The regularization, the
cutoff study and the dependence on chemical potential and temperature are in the
SM (\ref{sec:hall_regularization}).

In the bulk we read the driven invariant, the spin-Chern number $C_s$, from the winding of the unfolded Wilson loop of the projected-spin operator $P\hat S_z P$ on each constant-$k_z$ plane, and its gapless points, the spin-Weyl nodes, are the zeros of the projected-spin gap $2\min|\lambda(P\hat S_z P)|$ over the BZ~\cite{Prodan2009,Yu2011Z2Invariant,Lin2024SpinResolved,WiederBernevig2018Axion,Wieder2020HOFA,GonzalezUribe2023SWTI}. Two independent criteria fix the phase boundary: the closure of the bulk charge gap and the sign change of the $\Gamma$-point band-inversion parameter $\mathcal{M}(E_0,\phi,\omega)=\tfrac14\operatorname{Tr}[\hat{\Gamma}_5\hat H(\mathbf 0)]$, which marks the trivial insulator~\cite{zhang2009,liu2010}. We obtain the momentum-resolved surface spectra from the imaginary part of the semi-infinite surface Green's function, computed by L\'opez-Sancho decimation of the driven bulk~\cite{LopezSancho1985}. The full derivations (\ref{apx_b}, \ref{apx_c}), the model parameters (\ref{apx_a}) and the convergence tests (\ref{apx_sambe}) are collected in the SM.


\section{Discussion}\label{sec:discussion}

The central result is a microscopic mechanism linking the optical waveform to both surface and bulk electronic structure. The Peierls factor changes the magnitude and phase of the elementary hoppings, while ordered two-step paths generate couplings absent from the equilibrium model. The interference of these paths depends on the bond direction and on the relative phase of the two colors. Consequently, the parameters $(E_0,\omega,\phi,E_{2\omega}/E_{\omega})$ provide complementary controls: amplitude and frequency primarily tune the bulk orbital reordering, whereas the relative phase selects the sign of the surface Dirac mass.

The two counter-rotating components contribute masses of opposite sign. Near their compensation, the mixed two-color term determines the phase-dependent mass. Advancing $\phi$ by $\pi$ reverses this mass while preserving the gap magnitude, and therefore reverses both the out-of-plane spin polarization and the local Berry curvature (Fig.~\ref{fig:gap-control}). Spectral and spin-sensitive probes thus access different aspects of the same state: the gap measures the magnitude of the mass, while the spin texture and Hall response reveal its sign. Changing the phase also preserves the amplitudes of the two optical components, allowing waveform orientation to act as a control parameter at fixed cycle-averaged incident intensity.

In the bulk, the generic bicircular waveform breaks time-reversal ($\mathcal T$) and inversion ($\mathcal P$) symmetry. The equilibrium $\mathbb Z_2$ index is then no longer defined, and we characterize the driven system using the spin-Chern number of the projected-spin operator~\cite{Prodan2009}. The spin-valence gap closes at isolated spin-Weyl points while the electronic gap remains open, allowing the spin-Chern number to change between parallel $k_z$ planes (Fig.~\ref{fig:spin-gap}). This behavior identifies the spin-Weyl topological insulator~\cite{Lin2024SpinResolved,GonzalezUribe2023SWTI}.
Increasing the field amplitude then moves the system through two distinct spectral changes. First, the spin-resolved structure evolves while the charge gap stays open. Second, the electronic gap closes at the transition before reopening in the trivial regime. Only the second is a closing of the charge gap, and the first is invisible to any probe that measures only the charge spectrum, which is why the spin-resolved diagnostic of Fig.~\ref{fig:spin-gap} is needed to separate them. The loss of opposite Wilson-loop winding and the reversal of orbital ordering provide complementary views of this reconstruction (Figs.~\ref{fig:phase-transition} and \ref{fig:band_inversion}). The surface spectrum supplies its boundary manifestation: the Dirac branch is reconstructed near the transition and is absent from the gap in the final insulating state. The phase diagram hence links changes in the microscopic hoppings to the orbital composition, spin-resolved topology, and boundary spectral weight.

\noindent The effective-Hamiltonian description must be distinguished from the full periodic dynamics. A cycle-averaged Hamiltonian does not by itself include micromotion, resonant replica hybridization, or anomalous quasienergy topology~\cite{GoldmanDalibard2014,Rudner2013}, and low-frequency effective constructions also accumulate errors near photon-sector crossings~\cite{Vogl2020,Mikami2016}. As an independent check of the invariant, we reproduced the spin-Chern number using \textsc{PythTB}~\cite{pythtb} and an extension for the calculation of the spin-resolved Wilson loops~\cite{Lin2024SpinResolved,WiederBernevig2018Axion,Wieder2020HOFA}. Both implementations use the same driven Hamiltonian and agree in the topological and trivial regimes (Fig.~\ref{fig:wilson-compare}).

\noindent The reconstruction suggests complementary experimental tests. Time-
and angle-resolved photoemission can track the surface spectral weight, the
opening of the gap and the transfer of orbital
character~\cite{Sobota2012,Wang2013,Mahmood2016,Ponzoni2023}, spin-resolved
measurements can test the reversal of $S_z$ between $\phi=\pi/2$ and $3\pi/2$,
and phase-resolved transverse-current measurements the correlated Hall sign
reversal. Light-induced anomalous Hall currents have been observed in a driven
Dirac material~\cite{McIver2020}, and a half-integer surface Hall conductance
isolated in a semi-magnetic heterostructure~\cite{Mogi2022}. Two caveats apply
to the comparison: in spin-resolved photoemission the probe-polarization matrix
elements can make the photoelectron spin differ from the initial-state
texture~\cite{Jozwiak2013}, and in transport the measured sheet conductance
also contains the opposite surface, bulk channels and driven occupations, so
isolating the single-cone contribution needs surface-selective gating or a
layer-resolved geometry. Reference~\cite{Xu2021LightQAHE} predicts a
light-induced surface Hall contribution of the same magnitude, and reports that
only the outermost quintuple layers carry it while the interior remains silent,
so the control there is confined to the boundary and is exhausted once the
helicity, which fixes the sign, has been chosen. Here the sign is instead
selected continuously by the orientation of a waveform of fixed helicity, twice
within one optical period, and the same waveform carries the bulk across a
topological boundary. What a single color of this same construction does on
its own, a Weyl-semimetal wedge with Fermi arcs rather than a phase-tunable
surface gap, is worked out in (\ref{apx_single}). The two calculations also sit
in different regimes: that
work is evaluated at $\hbar\Omega=5$~eV, far above the gap and, as its authors
note, chosen for the accuracy of the high-frequency expansion rather than for
experimental convenience, whereas the dressed-hopping construction used here is
built below the gap, at the photon energies where the surface response is both
strongest and least contaminated by real absorption.

\noindent The surface model also carries the hexagonal warping of the Bi$_2$Se$_3$ cone, through the $\lambda_z$ term of the $\mathbf a_i$ hoppings, whose $\hat\sigma_3$ component grows as $k^{3}\cos3\theta$ away from $\overline{\Gamma}$, and the drive dresses it together with the mass. Warping does not touch the sign physics, since the mass at $\overline{\Gamma}$ still fixes the sign of the Berry-curvature core, but it makes the dressed lower band rise above the Dirac point along one set of $\mathcal C_3$-related directions, so the chemical-potential window for a half-quantized reading is one-sided, between the Dirac point and the conduction-band edge, and the half-quantum is reached only asymptotically with the cutoff that isolates the cone (\ref{sec:hall_regularization}).

\noindent The field parameters set the experimental window, and the
low-frequency construction fixes them almost entirely through the single
combination $A=E_0/\omega$. The photon energy is chosen so that the fundamental
stays below the smallest direct gap of the model, $0.219$~eV, which the band
inversion places away from $\Gamma$, on the ring where the valence band reaches
its maximum: at $\hbar\omega=0.14$~eV ($\lambda_\omega\simeq8.86~\mu\mathrm{m}$) the fundamental sits at $0.64$ of that gap,
and the second harmonic, $0.28$~eV ($\lambda_{2\omega}\simeq4.43~\mu\mathrm{m}$), lies below the $0.3$~eV gap of Bi$_2$Se$_3$
and below the $0.37$~eV direct gap at $\Gamma$, exceeding the model gap only on
that ring, over $0.04\%$ of the Brillouin zone, so that single-photon absorption
is confined to a thin shell of bulk states far from the surface cone. At this
photon energy, the fundamental wavelength lies within the experimentally demonstrated range of femtosecond infrared sources near $9~\mu\mathrm{m}$~\cite{Qu2019MidIR,Villa2021MidIR,Liu2024LWIR}. At this photon energy the surface working point of Fig.~\ref{fig:gap-control} is
$E_{\omega}=1.35$ and $E_{2\omega}=3.79$~MV\,cm$^{-1}$ in the crystal, that is
$21$~GW\,cm$^{-2}$ in total, below the bulk transition at $1.45$~MV\,cm$^{-1}$. Because the dressed Hamiltonian depends on the two fields almost only
through $A$, the same physics is reproduced at any other photon energy with a
proportionally scaled amplitude: at $\hbar\omega=0.20$~eV the compensating
ratio is unchanged and the surface mass is the same with
$E_{\omega}=1.93$~MV\,cm$^{-1}$, the bulk transition moving from $1.45$ to
$2.07$~MV\,cm$^{-1}$, but the second harmonic then lies above the gap.


\section{Conclusions}

We have shown that counter-rotating bichromatic light provides a route to control both surface Dirac states and bulk topology in Bi$_2$Se$_3$. The microscopic mechanism combines the renormalization of elementary hoppings by the zero-harmonic Peierls factors with additional couplings generated by virtual two-step processes. The relative phase between the two colors controls their interference, while the field amplitude and driving frequency tune the strength of the electronic reconstruction.

\noindent At the surface, the drive generates a Dirac mass whose sign is selected by the waveform orientation. Near the compensation of the single-color contributions, the mixed two-color term determines the phase dependence of the gap. Reversing the mass preserves the gap magnitude while reversing the out-of-plane spin polarization and the intrinsic surface Hall response. The gap, spin texture, and Hall signal therefore provide complementary signatures of the same optically controlled surface state.

\noindent In the bulk, increasing the drive amplitude drives the transition from a spin-Weyl topological insulator to a trivial insulator. The spin-resolved Wilson loops and projected-spin spectrum identify the evolution of the spin-Chern structure, while the orbital band inversion and the disappearance of the in-gap surface state reveal the underlying electronic reconstruction. Together, these results connect the microscopic light-induced hopping processes to the bulk phase diagram and its boundary signatures.

The predicted gap modulation, spin reversal, and surface-state reconstruction motivate phase-resolved photoemission and transverse-response measurements. Extending the present effective-Hamiltonian treatment to finite pulses, driven occupations, and relaxation will connect these spectral predictions to experimentally measured responses. Bichromatic driving thus offers a common framework for controlling the sign of a surface Dirac mass and the topology of the three-dimensional electronic bands.


\section*{Data availability}
The code that constructs the dressed Hamiltonians and the data behind every figure are available from the corresponding author upon reasonable request.

\begin{acknowledgments}
V.B., O.L. and A.C. acknowledge the Sistema Nacional de Investigaci\'on de Panam\'a for partial financial support. We thank Prof.~M. Santamar\'ia and Prof.~N. Correa for logistical support at the Centro de Investigaci\'on en T\'ecnicas Nucleares, Universidad de Panam\'a. V.B. and O.L. acknowledge the Secretar\'ia Nacional de Ciencia y Tecnolog\'ia (SENACYT) for undergraduate scholarships supporting their B.Sc. studies and thesis work, and the Grupo de Investigaciones en Astronom\'ia, Astrof\'isica y Ciencias Espaciales (GIAACE) for computational resources.
\end{acknowledgments}

\bibliography{apssamp}

\end{document}